\documentclass[prc,twocolumn,showpacs,nofootinbib,aps,longbibliography,superscriptaddress]{revtex4-1}
\usepackage[utf8]{inputenc}
\usepackage[T1]{fontenc}
\usepackage{color}
\usepackage{amsmath}
\usepackage{url}
\usepackage{graphicx}
\usepackage{amssymb}
\usepackage{appendix}
\usepackage[section]{placeins}
\usepackage{multirow}
\usepackage{dcolumn}
\usepackage{hyperref}
\usepackage{mathrsfs} 
\usepackage{bm}
\usepackage{xcolor}
\usepackage{soul}
\usepackage{array}
\usepackage{lipsum}
\usepackage{relsize}
\usepackage{amsfonts}
\usepackage{comment}
\usepackage{outlines}
\usepackage[normalem]{ulem}
\usepackage{natbib}
\usepackage{booktabs}
\usepackage[normalem]{ulem}

\newcommand{\NSnapshots}{N_\phi}
\newcommand{\nbasis}{n}

\definecolor{linkcolor}{rgb}{0,0,0.40} 
\hypersetup{%
    pdfsubject=Paper,
    pdfkeywords={nuclear physics} {Bayesian} {chiral EFT},
    unicode = true,
    breaklinks = true,
    colorlinks = true,
    linkcolor = linkcolor,
    citecolor = linkcolor,
    menucolor = linkcolor,
    urlcolor = linkcolor
}

\begin{document}

\title{LROM: Learned Reduced Order Model for single-neutron Optical Potentials}

\author{D. Shiu}

\email{shiu@frib.msu.edu}
\affiliation{Facility for Rare Isotope Beams, Michigan State University, East Lansing, Michigan 48824, USA}

\author{K. Beyer}
\email{beyerk@frib.msu.edu}
\affiliation{Facility for Rare Isotope Beams, Michigan State University, East Lansing, Michigan 48824, USA}

\author{E. Bonilla}
\email{edgardb@ucr.edu}
\affiliation{Department of Physics, University of California, Riverside, Riverside, California 92521, USA}

\author{P. Giuliani}

\email{giulianp@frib.msu.edu}
\affiliation{Facility for Rare Isotope Beams, Michigan State University, East Lansing, Michigan 48824, USA}

\author{K. Godbey}
\email{kgodbey@nvidia.com}
\affiliation{NVIDIA Corporation, Santa Clara, California 95051, USA}
\affiliation{Facility for Rare Isotope Beams, Michigan State University, East Lansing, Michigan 48824, USA}

\author{F. M. Nunes}
\email{nunes@frib.msu.edu}
\affiliation{Facility for Rare Isotope Beams, Michigan State University, East Lansing, Michigan 48824, USA}
\affiliation{Department of Physics and Astronomy, Michigan State University, East Lansing, Michigan 48824, USA}

\date{\today}

\begin{abstract}
Bayesian calibration of nuclear reaction models requires repeated evaluations of observables, making the cost of full-order calculations a practical limitation. In this article, we introduce a learned reduced-order model that represents solutions using reduced coordinates and learns a system of implicit equations that determines them. For neutron elastic scattering, we choose these coordinates as the amplitudes of a reduced basis constructed from full-order snapshots. The scattering equations guide the form of the implicit system, while the snapshots provide the data used to fit its coefficients. This hybrid physics and data-driven emulator enabled millions of full likelihood evaluations containing hundreds of cross section data sets in a few hours on commodity hardware for a global Bayesian calibration of a neutron optical potential. The freedom to choose reduced coordinates and tailor the form of their governing equations makes the approach straightforward to adapt to more computationally demanding models.
\end{abstract}

\maketitle

\section{Introduction}

Reaction experiments offer the most versatile probe to extract nuclear structure properties (e.g. \cite{wang2021,kay2022,salinas2026,paxman2026}). The measured reaction cross sections are typically analysed using reaction models, and this comparison between measurements and theory allows for the extraction of the desired nuclear structure information. The reliability of the nuclear structure inferred depends on the fidelity of the reaction model itself. In the last decade, significant effort has gone into studying the uncertainties in  reaction models by performing Bayesian analyses \cite{lovell2018,Lovell_2020,catacora2021,surer2022,sullivan2026}. These studies allow us to quantify the uncertainties of the models and to identify the best path to reduce them \cite{catacora2019}. 

Optical potentials, a pervasive ingredient in most reaction theories, are known to be a dominant contributor to the uncertainty budget in reaction models (see \cite{hebborn2023optical} for a recent review on optical potentials). The optical potential, an effective interaction between fragments and the target nucleus, arises from the projection of the multi-channel reaction space onto the ground state of the target \cite{feshbach1958}. In principle, it can be rigorously determined from the underlying microscopic theory (see as examples \cite{burrows2017,rotureau2018,idini2019,burrows2020,whitehead2021}), but is most often calibrated to a large corpus of scattering and reaction data. In addition to its real component, the optical potential contains an imaginary component that accounts for flux lost to other channels not included in the model space. 

It has long been understood that the optical potential varies from isotope to isotope, as well as with beam energy. In order to capture these variations systematically, since the early days of the field, global parameterizations for the optical potential were introduced (e.g. Chapel Hill \cite{ch89} and Koning-Delaroche \cite{koning2003local}). A global parameterization provides the optical potential across the nuclear chart, for a wide range of beam energies. Such paramterizations can contain $20-50$ parameters and include thousands of data points in the calibration. Examples of recently developed Bayesian uncertainty quantified optical potentials include the uncertainty-quantified Koning–Delaroche potential (KDUQ) \cite{pruitt2023uncertainty} (based on the original Koning-Delaroche parameterization \cite{koning2003local}) and the East Lansing Model (ELM) \cite{beyer2026} (which can be thought of as a new generation Lane potential designed to better extrapolate away from the valley of stability). For either KDUQ and ELM, the calibration required tens of of thousands of CPU hours in a large cluster.

While KDUQ and ELM are a leap forward in quantifying uncertainties in reaction models, much work remains to be done. There are many conditions that have been left unexplored due to the computational toll. An example is the optical potential radial form: there are several equally valid families of radial functions that could be considered. Moreover, from microscopic considerations, we know that the optical potential is non-local \cite{rotureau2018,PEREY1962353} (both KDUQ and ELM are local).  In addition, optical potentials should satisfy the dispersion relation \cite{dickhoff2019} (neither KDUQ nor ELM do). These complications are swept under the rug, by including in the statistical model a fitted model discrepancy. However, targeted studies will allow us to incorporate the most relevant effects and reduce model uncertainty. Along with the uncertainties in the reaction model, there are also assumptions on the statistical model itself, concerning the error structure of the data, the model error, and whether or not one should temper the likelihood relative to the prior information. Answering all these questions requires a forbidding  increase in the computational cost and calls for significant speed-ups in the global calibrations.

This is where surrogate models come in \cite{bonilla2022training,melendez2022model,boehnlein2022colloquium}. These approximate models that are trained on  high-fidelity solvers, allow for order-of-magnitude speed-ups. Over the last few years, the field has made great progress toward developing physics based emulators for scattering, which provide predictions for a variety of reaction observables. These include earlier works on
projection-based emulators such as the Reduced Basis Method~\cite{furnstahl2020efficient,drischler2021toward,drischler2023buqeye} and the development of ROSE - the Reduced Order Scattering Emulator \cite{odell2024rose}. More recently, an extension to coupled-channel emulators has also been performed \cite{catacora2026wavefunction,catacorarios2026}. The basic idea of this class of reduced order models is to find an efficient projection of the 
solution space that is of lower dimensionality, while retaining all the important characteristics that depend on the controlling parameters.
While there are great speed-ups in the on-line portion of these emulators, there is also significant cost in the setup and the training. Namely, a large portion of the effort is spent on projecting the involved operators to find the algebraic equations to be solved. If the goal is to explore many different optical model conditions, one would like to be able to streamline this portion of the emulation too.

The main goal behind the approach we present in this work is to sidestep the projection to determine the equations, and instead learning the equations themselves from the full order model data. This Learning Reduced Order Model (LROM) requires less effort to setup and provides more accuracy and speed than some of the established nuclear scattering emulators~\cite{odell2024rose}, bringing a new avenue to explore more reaction conditions of interest. This is precisely what we demonstrate with the results shown in this paper. 

Our contributions in this work sit within a broader context of data-driven model reduction, which include methods for inferring reduced operators from solution data~\cite{peherstorfer2016data,mcquarrie2023nonintrusive} and jointly learning reduced coordinates and their governing dynamics~\cite{champion2019data}. The methods are common to a broad set of dynamical systems applications, spanning climate and chemical reactor modeling~\cite{peherstorfer2016data}, steady convection-diffusion~\cite{mlinaric2023optimal}, fluid mechanics~\cite{couplet2005calibrated}, power-system dynamics~\cite{sharma2021data}, electric interconnect modeling~\cite{bradde2022data}, quantum many-body systems~\cite{cook2025parametric}, and linear response of atomic nuclei~\cite{jin2025surrogate}. Similarly, our use of implicit residuals during training is reminiscent of methods in implicit curve fitting and rational approximation \cite{taubin1991estimation,mangan2016inferring,kaheman2020sindy,sanathanan1963transfer}.

The rest of this paper is organized as follows: In Section~\ref{sec: formalism}, we briefly introduce the reduced basis method through its application to a simple scattering example, describing how we construct the reduced coordinates and the projected equations. We use that example to motivate and develop the LROM formalism, where the governing equations are now inferred from data. In Section~\ref{sec:results}, we benchmark the emulator’s accuracy and computational cost against the established ROSE method~\cite{odell2024rose}. We use the LROM to perform a global Bayesian calibration of a neutron optical potential and quantify predictive uncertainty in the resulting angular distributions. Finally, we present our conclusions and outlook in Section~\ref{sec: conclusions}. The companion website~\cite{lrom_companion} contains the open source code, guided examples, and the Bayesian posterior samples for the calibration.

\section{Formalism}\label{sec: formalism}

In this section we build up the mathematical framework for the LROM emulator. We follow the notation and numerical choices from  Ref.~\cite{odell2024rose}.
\subsection{Primer on Reduced Basis Methods}
To illustrate the Reduced Basis Method (RBM)~\cite{bonilla2022training,quarteroni2015reduced}  formalism~\cite{bonilla2022training}, let us consider the s-wave radial part of the scattering Schrodinger equation $H\phi=E\phi$ for neutrons impacting on an isotope $(N,Z)$ and energy $E$~\cite{thompson2009nuclear}: 
\begin{equation}
\begin{aligned}\label{Eq: Scattering Hamiltonian}
\Big({-}\frac{\hbar^2}{2\mu}\frac{d^2}{dr^2}+V(r;\alpha)
-E\Big)\phi(r;\alpha)=0.
\end{aligned}
\end{equation}
We choose the potential as a local real volume Woods-Saxon shape:
\begin{equation}\label{eq: woodssaxon}
    V(r,\alpha) = -V_v\Big[1+\text{exp}\Big( \frac{r-R_v}{a_v}\Big)  \Big]^{-1},
\end{equation}
with controlling parameters $\alpha = \{V_v,R_v,a_v\}$. 
Traditional numerical approaches to solve this problem include those that integrate the equation in a discretized coordinate grid (Numerov \cite{10.1093/mnras/84.8.592} and Runge-Kutta \cite{kutta1901beitrag, runge1895numerische}), and those that expand the equation in a pre-selected basis of functions (R-matrix approaches \cite{lane1958r, descouvemont2010r,Beyer_JITR}) . We will call any of these methods a full order model (FOM), and within them, the wavefunction is characterized by $\mathcal{N}$ variables $\phi(r;\alpha)_\mathcal{N}$, for example its values on the discretized grid, or its coefficients in the pre-defined basis. 

Many reduced order model approaches operate by finding an approximate representation for the high-dimensional wavefunction, characterizing this compressed version by $n\ll\mathcal{N}$ variables: $\phi(r,\alpha)_\mathcal{N}\approx\hat\phi(r,\alpha)_n$. The reduced basis method obtains this compression by expanding the wavefunction in a tailored basis:
\begin{equation}\label{eq:RBM}
    \hat{\phi}(r,\alpha)
    =
    \phi_0(r) + \sum_{k=1}^{\nbasis} a_k(\alpha)\phi_k(r), 
\end{equation}
where the basis elements $\phi_k(r)$ are usually informed by FOM solutions, also called snapshots. The term $\phi_0(r)$ is an optional function that can be used to center the solutions around a fixed curve and to enforce boundary conditions. Following~\cite{odell2024rose}, we apply principal component analysis (PCA) to the deviations of the FOM solutions from the reference term $\phi_0(r)$. We compute the principal
components by singular value decomposition (SVD) of the centered snapshot matrix, giving the reduced basis:
\begin{equation}
     \{ \phi_k\}_{k=1}^{\nbasis} = \text{PCA} \Big[\{\phi(r,\alpha_m)-\phi_0(r) \}_{m=1}^{\NSnapshots}\Big]\label{Eq:POD_basis}.
\end{equation}

\begin{figure}[t]
    \centering
    \includegraphics[width=1\linewidth]{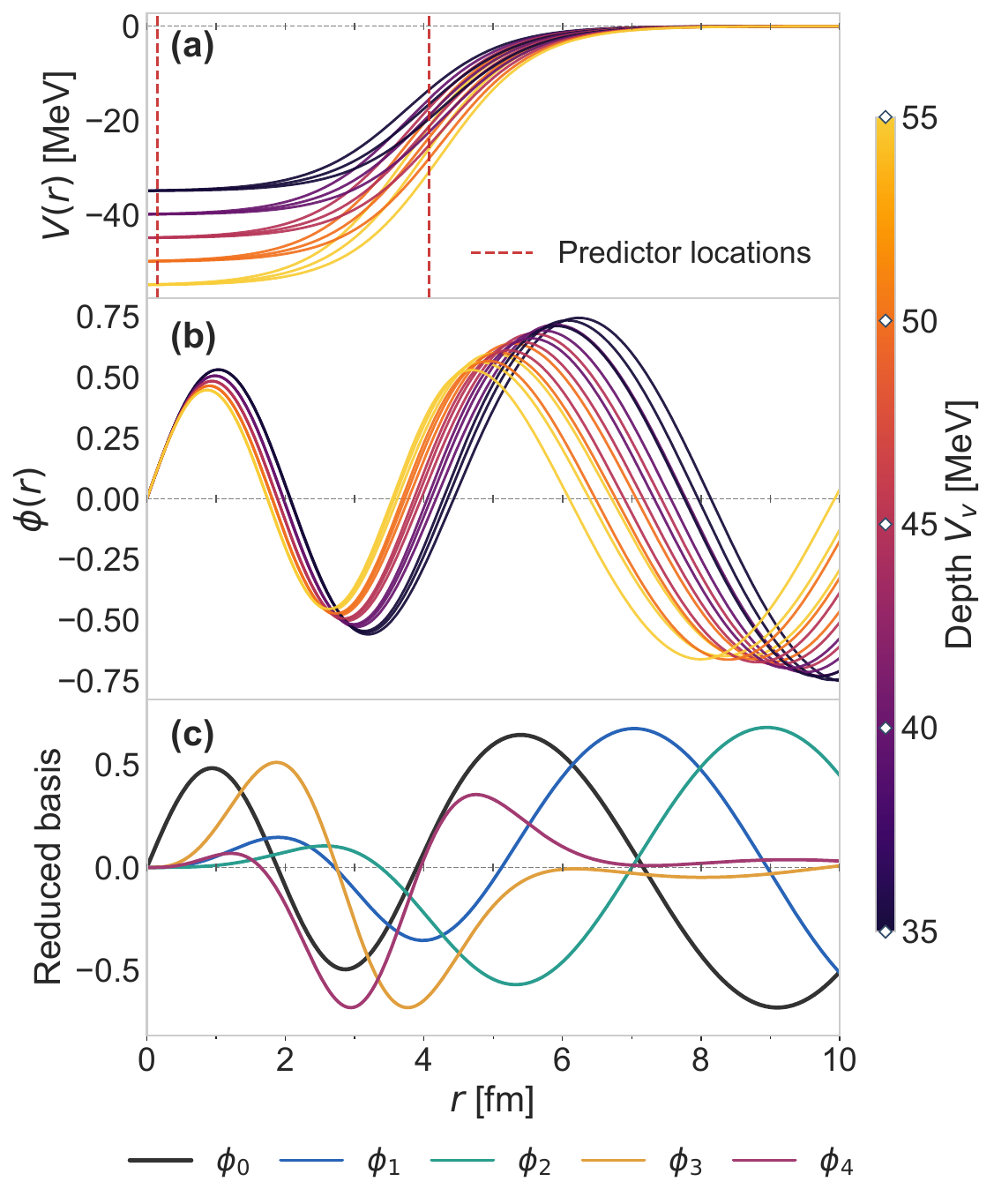}
       \caption{Woods--Saxon potentials (a) and corresponding full-order wavefunction snapshots (b) for neutron scattering on $^{40}$Ca at 14.1~MeV and fixed diffuseness $a_v=0.6718$~fm. The displayed curves span depths from 35 to 55~MeV and radii from 3.76 to 4.24~fm. Red dashed lines mark the radii at which the potential is evaluated for the LROM predictors~\eqref{eq:lrom-predictors}. Panel (c) shows the reference wavefunction $\phi_0$ at $V_v=45$~MeV and $R_v=4.00$~fm and the four reduced basis, rescaled for visibility. The reduced basis were built from 15 FOM snapshots spanning depths from 40 to 50~MeV and radii from 3.80 to 4.20~fm.}
    \label{fig:lrom-manifold}
\end{figure}

Figure~\ref{fig:lrom-manifold} shows several potentials $V(r,\alpha)$ from Eq.~\eqref{eq: woodssaxon} (a), the associated solutions obtained through an integrating FOM (b), and the first four reduced basis calculated through Eq.~\eqref{eq:RBM} with $\nbasis=4$ and $\phi_0$ as the FOM solution at a central parameter value $\alpha_c$.

Once the reduced basis $\phi_k(r)$ has been selected, we need to construct the governing equations that will give us the parametric dependence of the coefficients $a_k(\alpha)$. A standard way in many applications of the RBM is to use the Petrov-Galerkin method~\cite{bonilla2022training,quarteroni2015reduced} to project the original equation~\eqref{Eq: Scattering Hamiltonian} into a small subspace, usually spanned by the reduced basis itself:
\begin{equation}
\begin{gathered}
  \langle \phi_j |
  \Bigl(-\frac{\hbar^2}{2\mu}\frac{d^2}{dr^2}
        + V(r;\alpha) - E\Bigr)
 | \hat\phi \rangle = 0, \\
  j = 1,\ldots,\nbasis.
\end{gathered}
\label{eq:lrom-galerkin-projection}
\end{equation}
With Dirac notation for the inner product: $\langle \phi_j| H-E| \phi_i \rangle = \int \phi_j^*(r) \big[H-E\big] \phi_i(r) dr$. 

The projection equations can be precomputed if the parametric dependence of the operators is affine, which means that $V(r,\alpha)$ can be separated as the sum of products of functions that exclusively depend on $\alpha$ and those that depend on $r$. For the Woods-Saxon potential~\eqref{eq: woodssaxon} this happens when we keep the radius $R_v$ and diffuseness $a_v$ fixed, and the amplitude $V_v$ is the only variable. In that case, $\alpha=V_v$, and the Galerkin projection gives a system of $\nbasis\times\nbasis$ equations:
\begin{equation}
  (M_0+\Delta V_v\,M_1)\,\vec a=\Delta V_v\,\vec c_1,
  \label{eq:lrom-galerkin-depth}
\end{equation}
where $\Delta V_v=V_v-V^{\mathrm{c}}_{v}$, for the central parameter $V_v^{c}$ that is used to build the central solution: $\phi_0(r) = \phi(r,V_v^{c})$. The matrices $M_0$ and $M_1$, as well as the vector $\vec c$ characterize the parametric dependence of the coefficients $a_k(\alpha)$, and are pre-computed as projections of the involved operators:
\begin{equation}
\begin{aligned}
  (M_0)_{jk}
    &= \left\langle \phi_j \middle|
       -\frac{\hbar^2}{2\mu}\frac{d^2}{dr^2}
       +V(r;V_{v}^\mathrm{c})-E
       \middle| \phi_k \right\rangle, \\
  (M_1)_{jk}
    &= -\langle \phi_j \mid f(r) \mid \phi_k \rangle, \\
  (\vec c_1)_j
    &= \langle \phi_j \mid f(r) \mid \phi_0 \rangle,
  \qquad j,k=1,\ldots,\nbasis,
\end{aligned}
\label{eq:lrom-galerkin-blocks}
\end{equation}
where the function $f(r)=-\frac{V(r,V_v)}{V_v}$ is the dimensionless Woods-Saxon shape function used to build Eq.~\eqref{eq: woodssaxon}. 

If we are interested in varying the other non-affine parameters, such as $R_v$ and $a_v$, techniques like the Empirical Interpolation Method~\cite{barrault2004empirical} help construct affine approximations of the operators involved: $V(r,\alpha)\approx \sum_i^{n_V} b_i(\alpha)V_i(r)$. In this case, Eq.~\eqref{eq:lrom-galerkin-depth} will be modified by having $n_V$ matrices $M_i$ accompanied by their respective centered coefficients $\Delta b_i(\alpha)=b_i(\alpha) - b_i(\alpha_c)$:

\begin{equation}
\left[M_0+\sum_{i=1}^{n_V}\Delta b_i(\alpha)M_i\right]\vec a
      = \sum_{i=1}^{n_V}\Delta b_i(\alpha)\vec c_i.\\[3pt]
  \label{eq:full Galerkin}
\end{equation}

The RBM with Empirical Interpolation has enabled the construction of successful reduced order models in nuclear reaction theory~\cite{odell2024rose,catacora2026wavefunction,catacorarios2026}. Constructing the projected equations however requires access to the full order operators, and the accuracy of the reduced equations heavily depends on the quality of the affine approximation. Furthermore, we would not be able to pre-compute the equations if we decided to represent $\hat \phi$ using other types of reduced coordinates, like translations, dilations, or complex embeddings like the latent space of neural networks auto encoders~\cite{champion2019data}. These considerations motivated us to explore an alternative way to construct the governing reduced equations. 

\subsection{The Learned Reduced Order Model}

\begin{figure*}[t!]
    \centering
    \includegraphics[width=1\textwidth]{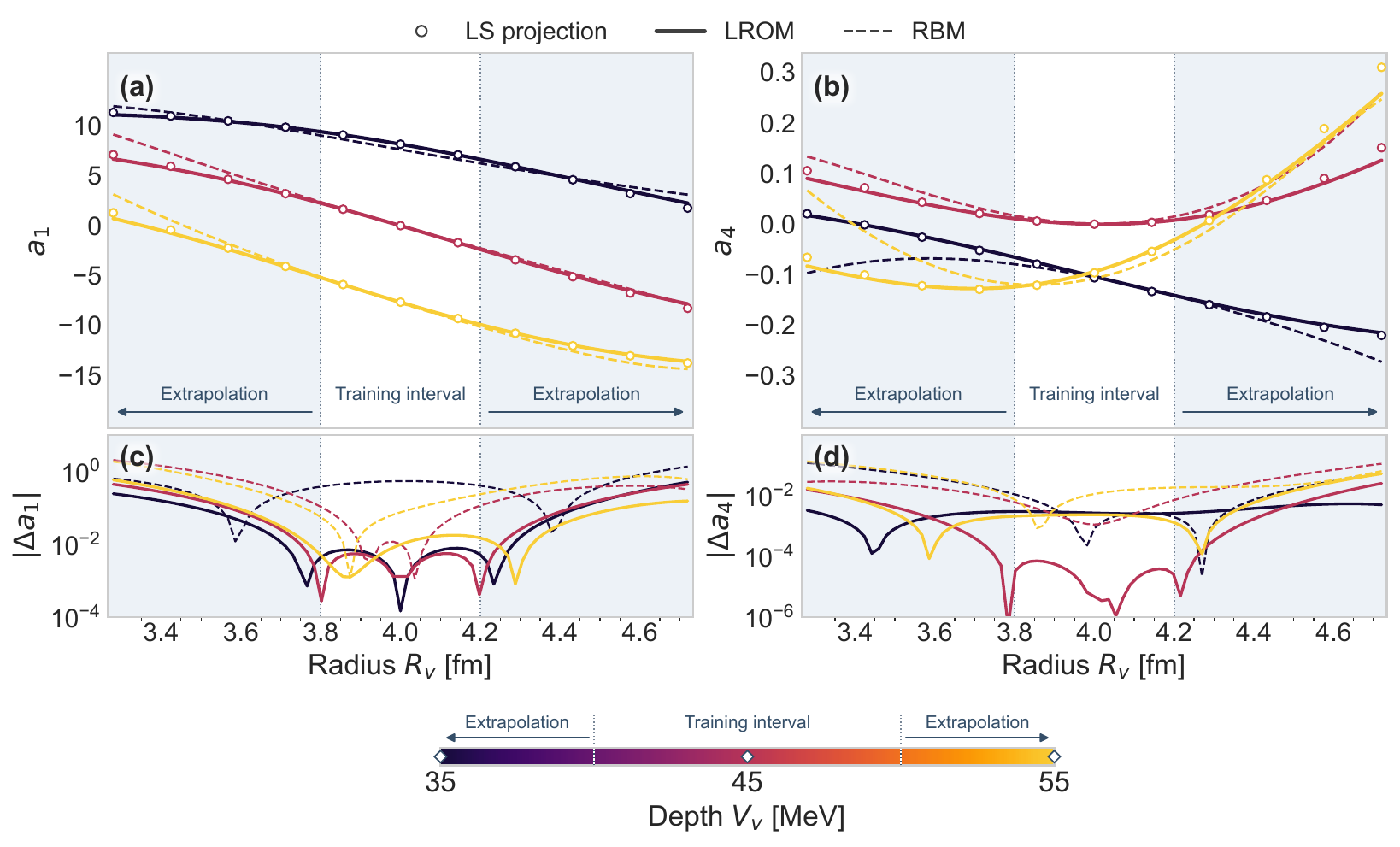}
    \caption{Reduced coordinates $a_1$ (a) and $a_4$ (b) for the Woods--Saxon example in Fig.~\ref{fig:lrom-manifold}, as $R_v$ varies at three depths $V_v$ and fixed diffuseness. Open circles show the least-squares coordinates of the full-order wavefunctions. Solid and dashed curves show the LROM and RBM predictions, respectively, using the same reduced basis of size $\nbasis=4$. Panels (c) and (d) show the absolute coordinate errors relative to the least-squares projections. Since the LROM error at the central value $\alpha_c$ is zero, it is omitted from the logarithmic plots (c) and (d). Shading and arrows in the upper panels mark radius extrapolation. The diamonds on the colorbar mark the three displayed depths, and the outward arrows mark depth extrapolation.}
    \label{fig:lrom-coordinates}
\end{figure*}

The key realization for LROMs is that, once the full-order operators have been projected, the reduced equation compresses them to the entries of a few matrices and vectors. This suggests an alternative construction: we use the projected equation to guide the form of the reduced system and learn its matrix and vector entries directly from full-order solutions. We generalize Eq~\eqref{eq:full Galerkin} to
\begin{equation}
  \begin{gathered}
    F_\Lambda[\alpha,\vec a]
    = \left[I+\sum_{j=1}^{K}p_j(\alpha)M_j\right]\vec a
      - \sum_{j=1}^{K}p_j(\alpha)\vec c_j,\\[3pt]
  \end{gathered}
  \label{eq:lrom-implicit-system}
\end{equation}

where:
\begin{equation}\label{eq: Lambda}
\Lambda=\{M_j,\vec c_j\}_{j=1}^{K}
\end{equation}
collects the $K$ matrices and vectors to be learned, which we would refer to as the \emph{learnable weights} of the LROM.

The two main differences between Eq.~\eqref{eq:full Galerkin} and the generalized version~\eqref{eq:lrom-implicit-system} are the replacement of $M_0$ by an identity matrix $I$, and the replacement of the empirical interpolation terms $\Delta b_j(\alpha)$ by the generic `predictors' $p_j(\alpha)$. The identity matrix fixes the normalization of the equation: for each $\alpha$, the predicted coefficients $\vec a(\alpha)$ are determined by the root of $F_\Lambda[\alpha,\vec a]=\vec 0$, and left-multiplying the equation by any invertible matrix preserves its roots and thus the dependence of $\vec a$ on $\alpha$. We adopt this normalization in the generalized equation, leaving the constant matrix fixed during training and leaving fewer weights $\Lambda$ to learn.

The predictors $p_j(\alpha)$ generalize the depth increment $\Delta V_v$ and the empirical interpolation coefficients $\Delta b_j$ to variations in several potential parameters. In principle, they can be any functions of $\alpha$ that let the reduced equation vary so that its roots track the reduced coordinates of the full-order solutions.
Our choice of predictors is inspired by the empirical interpolation method, which uses evaluations of the potential at selected radii $r_j$ to construct an approximation to the potential.
We select the radii $r_j$ using the MaxVol algorithm~\cite{Goreinov_2010,odell2024rose}. The red dashed lines in Fig.~1(a) mark the two radii selected for the Woods--Saxon simplified example. The potential is sampled once in the interior and once in the surface region, so the two predictors probe how the potential varies in these regions. We center these evaluations by subtracting their values at the reference parameters $\alpha_{\rm c}$,
\begin{equation}
  p_j(\alpha)=V(r_j;\alpha)-V(r_j;\alpha_{\rm c}).
  \label{eq:lrom-predictors}
\end{equation}
By construction, $p_j(\alpha_{\rm c})=0$ for every $j$. The reduced equation then becomes $F_\Lambda[\alpha_{\rm c},\vec a]=\vec a$, so its root is $\vec a(\alpha_{\rm c})=\vec 0$ and the reconstructed wavefunction in Eq.~\eqref{eq:RBM} recovers the reference solution $\phi_0(r)$ for any choice of $\Lambda$.

Our goal is then to learn weights $\Lambda$ such that the roots $\vec a(\alpha)$ of $F_\Lambda[\alpha,\vec a]=\vec 0$ in Eq.~\eqref{eq:lrom-implicit-system}
yield reconstructed wavefunctions $\hat\phi(r;\alpha)$ that closely approximate the full-order solutions $\phi(r;\alpha)$. We can measure the quality of the reconstruction using the $L^2$ norm of the wavefunction error, and for each of the $N_\phi$ full-order snapshots in Eq.~(4), we define the target coefficients as those that minimize this error for every training parameter sample $\alpha_m$:
\begin{equation}
  \vec a_m^{\,\mathrm{LS}}
  = \operatorname*{arg\,min}_{\vec a}
    \left\|\phi(r,\alpha_m)
          -\hat\phi(r,\vec a)\right\|^2,
  \label{eq:lrom-target-coordinates}
\end{equation}
where $\hat\phi(r;\vec a)$ denotes the expansion in Eq.~\eqref{eq:RBM} evaluated at the trial coefficients $\vec a$. The target coefficients are obtained by projecting each centered snapshot onto the orthogonal reduced basis, extracted from the SVD used to construct the basis.

One way to learn the weights $\Lambda$ is to solve the reduced equation at each training point $\alpha_m$ and fit its roots to the target coefficients. Because the roots depend nonlinearly on $\Lambda$, evaluating this
objective requires solving the reduced system at every training point for each trial set of weights. We can change the objective function by evaluating the reduced equation at the known target coefficients
and minimizing its resulting residual instead:
\begin{equation}
  {\Lambda}^\star
  = \operatorname*{arg\,min}_{\Lambda}
    \sum_{m=1}^{N_\phi}
    \bigl\|F_\Lambda[\alpha_m,\vec a_m^{\,\mathrm{LS}}]\bigr\|^2.
  \label{eq:lrom-residual-fit}
\end{equation}
This approach---minimizing the equation residual at the target coefficients---is different than minimizing the coefficient error: $\sum_{m=1}^{N_\phi}\|\vec a_\Lambda(\alpha_m)-\vec a_m^{\,\mathrm{LS}}\|^2$, where $\vec a_\Lambda(\alpha_m)$ is the root of the reduced equation at $\alpha_m$ for the trial weights $\Lambda$. These two approaches represent different optimization problems and will in general yield different weights \cite{taubin1991estimation}. The advantage of optimizing Eq.~\eqref{eq:lrom-residual-fit} is that, since the target coefficients are held fixed, the procedure is a linear least-squares problem for the weights that can be solved in one step. 

Learning the reduced equation places an additional requirement on the training set. In a direct Galerkin construction in the RBM, the snapshots define the basis, and the reduced equations are obtained by projecting the full-order operator onto that basis. In LROM, the snapshots must also constrain the weights $\Lambda$. Each row of the reduced equation has $K(\nbasis+1)$ unknown weights, and each snapshot contributes $\nbasis$ scalar residual equations, one per row. To have at least as many informative equations as unknown weights, we require $N_\phi \ge K(\nbasis+1)+1$ snapshot solutions, where the extra snapshot accounts for the reference solution, which places no constraint on the weights. When the training set is too small or the equations are poorly conditioned, penalties such as ridge or lasso~\cite{brunton2022data} can stabilize the fit. Their effect on predictive accuracy can be assessed on held-out snapshots.

Figure~\ref{fig:lrom-coordinates} compares the LROM and RBM predictions for $a_1$ and $a_4$ with the least-squares coordinates of Eq.~\eqref{eq:lrom-target-coordinates} as the radius $R_v$ varies at three Woods--Saxon depths $V_v$. Both predictive methods use the same four basis functions and solve a $4\times4$ linear system at each parameter point. The RBM system is assembled by projecting the full radial operator at that point, while the LROM system is assembled from the two potential predictors (shown in panel (a) of Figure~\ref{fig:lrom-manifold}) and the weights $\Lambda$ learned during training. 

The LROM follows the least-squares coordinates more closely than the RBM with the direct Galerkin projection, with the clearest improvement in $a_4$ within the training region. Excluding the training snapshots, the LROM’s median absolute errors in $a_1$ and $a_4$ within both the radius and depth training intervals are lower than the RBM by factors of about 10 and 70, respectively. The improvement carries through to the radial wavefunctions reconstructed using all four coordinates. The LROM’s median relative radial $L^2$ error is lower than the RBM by a factor of about 10 within both training intervals and by a factor of about 5 outside either interval.

The Woods--Saxon example we have focused on until now illustrates the LROM construction for a single $s$-wave channel at a fixed energy $E$ and isotope $(N,Z)$. To compute the full elastic cross sections that we discuss in the next section we follow the procedure in Ref.~\cite{odell2024rose}.  First, we represent the radial wavefunctions on a common dimensionless
grid $s=kr$. We construct the predictors as in Eq.\eqref{eq:lrom-predictors}, but sample the
scaled potential $U(s)=V(s/k)/E_{\rm cm}$ at selected grid points $s_j$
and subtract the value at the reference controlling parameters. Through $k$ and
$E_{\rm cm}$, the predictors depend on the beam energy and target in
addition to any dependence already built into the optical potential,
as in the global Koning--Delaroche parametrization. 

We train a separate LROM for each partial-wave channel. A single LROM per channel can cover the full energy and isotope range of interest. For the global calibration, we divide the beam-energy range into windows and train a separate set of partial-wave emulators in each window to speed up the repeated likelihood evaluations.

We keep the reduced basis size $\nbasis$ and the number of operators $K$ as hyperparameters of the model that can be selected to achieve an accuracy target. For a given set of controlling parameters $\alpha$, which now includes the isotope and energy variables, we solve the reduced equations, reconstruct the radial wavefunctions, and we match each wavefunction to its asymptotic form to obtain the corresponding $S$-matrix  element. We then combine the partial-wave contributions to obtain the scattering amplitude and compute the differential elastic cross section~\cite{thompson2009nuclear}.

\section{Results}\label{sec:results}

\begin{figure}[t!]
    \centering
    \includegraphics[width=0.98\linewidth]{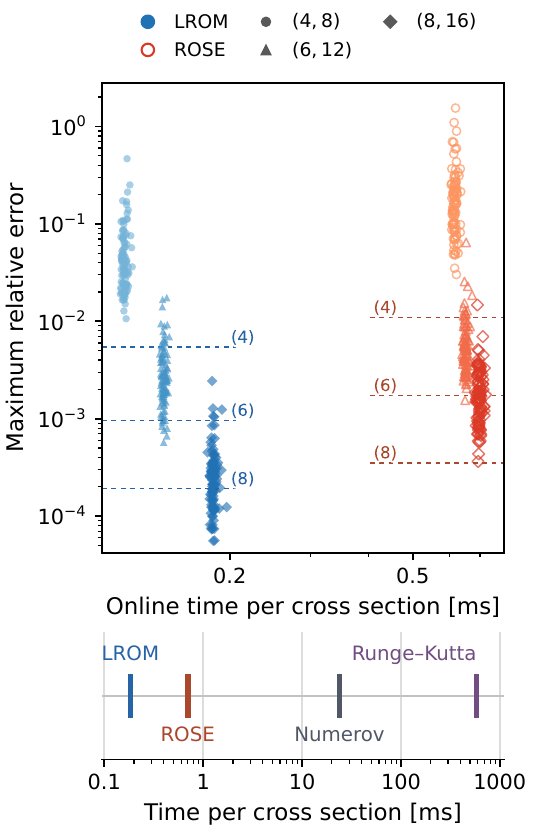}
    \caption{Computation Accuracy vs Time for $^{40}\mathrm{Ca}(n,n)$ at $14.1\,\mathrm{MeV}$ comparing the ROSE and LROM methods. The upper panel shows the maximum relative error over 179 angles versus the online CPU time for each differential cross section of the 100 held out potentials. Filled blue symbols denote LROM, and open red symbols denote ROSE. Symbol shapes identify the three configurations $(\nbasis,K)$. Short dashed lines show the median maximum cross-section error obtained by least-squares projection defined in Eq.~\eqref{eq:lrom-target-coordinates} onto each method's own basis. The labels in parentheses give the basis size $\nbasis$. The lower panel uses a separate time axis to show the median times for LROM and ROSE at $(8,16)$ and for the full-order Numerov and Runge--Kutta solvers.}
    \label{fig:rose-lrom-cat}
\end{figure}

We first benchmark LROM against ROSE~\cite{odell2024rose} for neutron elastic scattering on $^{40}\mathrm{Ca}$ at a laboratory energy of $14.1\,\mathrm{MeV}$, using a local complex Woods--Saxon optical potential with ten free parameters. Figure~\ref{fig:rose-lrom-cat} shows the comparison between the two methods for three choices of the basis size and operator count $(\nbasis,K)$.
For each of the 100 held-out potentials, we report the maximum relative error over the 179 angles (from the usual 180 degrees) with respect to the corresponding full-order solution, and the time the evaluation took.

Both methods construct their reduced bases from full-order solutions at the same 500 training potentials. LROM centers the snapshots on the full-order solution at the central potential, while ROSE uses the free solution as its reference. The count $K$ is the number of matrix--vector pairs in Eq.~\eqref{eq:lrom-implicit-system} for LROM and the number of empirical interpolation points for ROSE.

We time both methods on the CPU, evaluating one angular distribution at a time. Across the three configurations, LROM yields median maximum errors about $2$ to $7$ times smaller than ROSE's and evaluates a cross section about $4$ to $5$ times faster. At $(\nbasis,K)=(8,16)$, the median maximum errors are $\sim0.02\%$ for LROM and $\sim0.17\%$ for ROSE, with median evaluation times of $\sim0.2 \ \mathrm{ms}$ and $\sim0.7\ \mathrm{ms}$, respectively. The timings are affected by the particular code implementation beyond the method, since LROM batches operations across channels within each cross-section evaluation, while the ROSE driver evaluates the channels individually.

To distinguish the effect of basis truncation from errors in the coefficients obtained by solving the reduced equations, we also reconstruct the cross sections using least-squares projections of the held-out full-order wavefunctions onto each method’s own basis. With eight reduced basis, for example, the median maximum errors from these projections are $\sim0.02\%$ for LROM and $\sim0.04\%$ for ROSE. The LROM reduced equation comes close to its projection result, while the ROSE reduced equation at $K=16$ has about five times the error of its projection. The difference between the two reduced equations is therefore substantially larger than the difference between their basis projections.

\begin{figure}[t]
    \centering
    \includegraphics[width=1\linewidth]{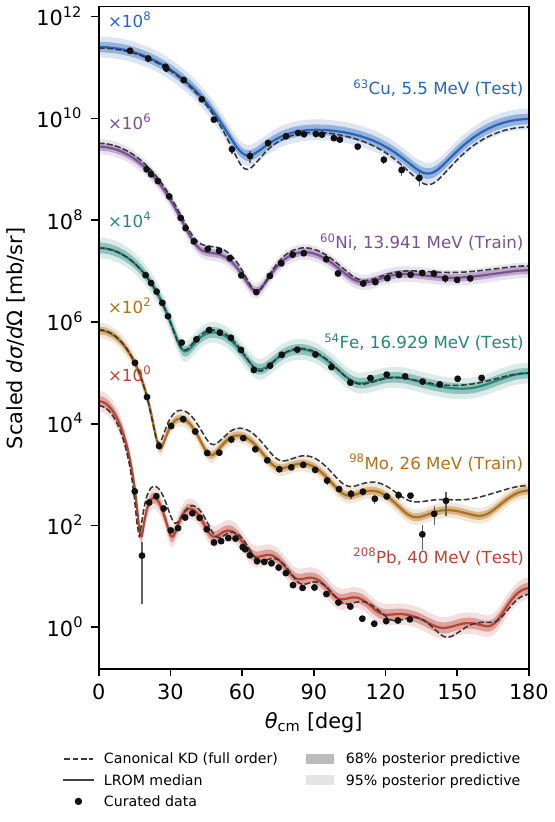}
    \caption{Representative neutron elastic-scattering angular distributions for two calibration cases (Train) and three held-out cases (Test). Points with error bars show the measurements after compound-elastic subtraction. Dashed curves show full-order Numerov calculations with the original Koning--Delaroche (KD) potential. Solid curves show the LROM posterior medians, and the darker and lighter bands show the central 68\% and 95\% pointwise posterior predictive intervals, respectively, constructed from 512 resampled posterior draws. The bands include optical-potential uncertainty, model discrepancy, and normalization uncertainty but omit measurement noise and uncertainty from the compound-elastic subtraction. The bands integrate over the posterior normalization shift for each calibration distribution and over the prior for each held-out distribution. Cross sections are multiplied by the indicated powers of ten for display.}
    \label{fig:global-cross-sections}
\end{figure}

Having obtained smaller cross-section errors and shorter evaluation times than ROSE in this first benchmark focused on neutrons on $^{40}$Ca, we now turn to a more challenging test and use LROM to perform a Bayesian calibration of the global Koning--Delaroche neutron optical potential~\cite{koning2003local}. For a detailed discussion on the Bayesian calibrations of optical potentials we guide the reader to Refs.~\cite{odell2024rose,beyer2026,pruitt2023uncertainty}.

For each proposed parameter set, the likelihood evaluation requires differential elastic cross sections across many target isotopes and incident energies. To illustrate the computational cost, one million likelihood evaluations at roughly 200 differential cross sections per evaluation would require about 56 days of serial forward solves on the CPU used for Fig.~\ref{fig:rose-lrom-cat}, using the median full-order Numerov time of $24\,\mathrm{ms}$ per cross section. In their KDUQ study, Pruitt et al.\ quantified uncertainties in the global optical potential using an estimated $4.2\times10^6$ posterior proposals, with approximately 50,000 CPU-hours devoted to sampling~\cite{pruittPersonalCommunication}.

We retrieve the neutron elastic-scattering data from the EXFOR experimental nuclear reaction data library~\cite{data2022exfor} records listed in the Supplemental Material of the KDUQ study~\cite{pruitt2023uncertainty}, yielding 579 angular distributions from 123 EXFOR entries. We exclude natural-element targets, quasi-elastic measurements, and records outside our selected laboratory energy range of 5--100~MeV. After applying these cuts and filtering individual data points for angular range and data quality, we retain 220 angular distributions from 56 EXFOR entries. These measurements span 41 isotopes with mass numbers from 24 to 209 and laboratory energies from 5 to 84~MeV. We use 180 distributions for calibration and hold out 40 for testing, keeping all distributions from each EXFOR entry in the same subset. To compare the measurements with predictions for direct elastic scattering, we subtract the compound-elastic contribution estimated with TALYS~\cite{koning2023talys} with default settings. The exact data used, as well as documentation of all data cleaning steps, TALYS inputs, and reconstruction of experimental errors, is available online\footnote{ \url{https://github.com/beykyle/nucleon-nucleus-data/ }}.


For the global calibration, we use three laboratory-energy windows: $[5,28)$, $[28,53)$, and $[53,100]$ MeV. Each partial-wave LROM uses 18 reduced basis functions and 22 matrix--vector pairs. We train the emulators on 884, 1,150, and 1,592 full-order Numerov cases in the three windows, respectively

We follow a standard statistical model for the Bayesian calibration~\cite{kennedy2001bayesian,beyer2026east}. We index the angular distributions by $d$ and the measured angles in distribution $d$ by $t=1,\ldots,n_d$. Each distribution has fixed $E_d$, $A_d$, and $Z_d$, so the input for an individual measurement is $x_{dt}=(E_d,A_d,Z_d,\theta_{dt})$. Working in log space, we have:
\begin{equation}
    \log y_{dt} + \epsilon_{dt} = \log \eta(x_{dt};\alpha) + \delta(x_{dt}),
\end{equation}
where $ y_{dt}$ is the experimentally measured cross section after compound elastic subtraction and $\eta(x_{dt};\alpha)$ is the corresponding LROM prediction. Within each angular distribution, the log-space experimental error and model discrepancies are modeled as independent zero-mean Gaussian vectors $\boldsymbol{\epsilon}_d\sim\mathcal{N}(\mathbf{0},\Sigma_{\rm exp,d})$ and $\boldsymbol{\delta}_d\sim\mathcal{N}(\mathbf{0},\Sigma_{\rm mod})$. The respective covariances are:
\begin{equation}
\begin{aligned}
  (\Sigma_{{\rm exp},d})_{tt'}
    &= \left(\frac{\sigma_{dt}}{y_{dt}}\right)^2 \delta_{tt'}
       + \sigma_{\rm norm}^2 + \frac{0.3^2\,|y_{dt}^{\rm CE}||y_{dt'}^{\rm CE}|}{y_{dt}y_{dt'}},\\
  (\Sigma_{{\rm mod},d})_{tt'}
    &= \gamma^2\delta_{tt'},
\end{aligned}
\end{equation}
where $\delta_{tt'}$ is the Kronecker delta. The first covariance matrix $\Sigma_{\rm{exp}}$ contains our information about experimental uncertainty, obtained from EXFOR and the experimental manuscripts when possible. This matrix includes uncorrelated statistical error in each point, $\sigma_{dt}$, and a correlated systematic uncertainty in  the overall normalization of each data set. As in Ref.~\cite{odell2022performing}, we assign a separate normalization shift to each distribution which, in our log-space model, have independent, zero-mean Gaussian priors with a common standard deviation $\sigma_{\rm norm}$. Marginalizing over the shift adds $\sigma_{\rm norm}^2$ to every entry of that distribution's experimental covariance matrix. The final term in the matrix includes an approximation of the uncertainty due to the compound elastic subtraction, which we take to be 30\% of the compound elastic contribution, $y_{dt}^{\rm{CE}}$. 

The second matrix $\Sigma_{\rm mod,d}$ is responsible for the expected theoretical model error, and it is usually difficult to estimate. 
We assume that the discrepancy is independent across measured angles and has a common log-space standard deviation $\gamma$. We infer $\gamma$ and $\sigma_{\rm norm}$ jointly with the optical parameters $\alpha$.

Taken together, these considerations lead to the likelihood for the data set, conditional on $\alpha,\gamma,$ and $\sigma_\text{norm}$, as the product of independent multivariate Gaussians, one for each cross section dataset:
\begin{equation}
\begin{aligned}
&\mathcal{L}(\mathbf y\mid\alpha,\gamma,\sigma_{\rm norm})\\
&\quad \propto \prod_{d=1}^{N_{\rm dist}}
  \mathcal{N}\!\left(
    \log\mathbf y_d;\,
    \log\boldsymbol{\eta}_d(\alpha),\,
    \Sigma_d
  \right),
\end{aligned}
\end{equation}
where $\Sigma_d=\Sigma_{{\rm exp},d}+\Sigma_{{\rm mod},d}$.

We vary 29 coefficients of the global Koning--Delaroche potential and fix the eight spin--orbit coefficients at their original values. The prior for the varied coefficients is a product of Gaussian distributions centered on the original Koning--Delaroche values, with standard deviations equal to $60\%$ of the magnitudes of those values. We restrict the prior to parameter sets for which the radius parameters are at least $1$~fm and the diffuseness parameters are at least $0.12$~fm at the calibration kinematics. We also require positive surface damping and transition width. For the model discrepancy scale $\gamma$ and the normalization width $\sigma_{\rm norm}$, we use lognormal priors given by $\log\gamma \sim \mathcal{N}(\log 0.18,\,0.85^2)$ and $\log\sigma_{\rm norm} \sim \mathcal{N}(\log 0.05,\,1^2)$.

The priors and likelihood specified above define a thirty-one-dimensional Bayesian posterior $P(\alpha,\gamma,\sigma_\text{norm}|\boldsymbol{y})$ we aim to sample from. In preliminary runs with conventional Markov Chain Monte Carlo sampling, posterior summaries were sensitive to the chains' starting points. We therefore used pocoMC~\cite{Karamanis2022} to sample the 31-dimensional posterior, obtaining more consistent posterior summaries across runs.

\begin{figure}[t]
    \centering
    \includegraphics[width=1\linewidth]{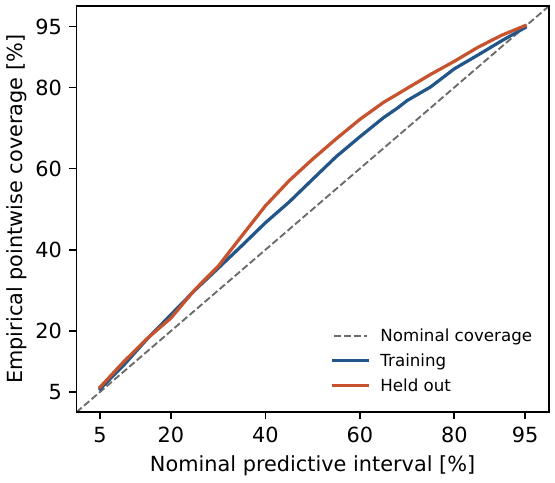}
       \caption{Empirical pointwise coverage of central posterior predictive intervals for 180 calibration distributions (5,124 measured angles) and 40 held-out distributions (1216 measured angles). At each nominal level, coverage is the fraction of measured cross sections that fall within the predictive intervals at their respective angles. The intervals propagate uncertainty in the optical potential, model discrepancy, overall normalization, experimental statistical errors, and compound-elastic subtraction. We integrate over each normalization shift conditional on the measured cross  sections for the calibration distributions and over its prior for the held-out distributions. The dashed line indicates equality between empirical and nominal coverage.}
    \label{fig:coverage}
\end{figure}

The pocoMC calibration required $\sim4.3\times10^6$ likelihood evaluations over 13 hours of wall time on a single NVIDIA GeForce RTX~3080 GPU, averaging $\sim 90$ full evaluations per second including sampler overhead. The weight-based effective sample size, computed from the normalized pocoMC posterior weights, was approximately 8,000~\cite{Karamanis2022}. The posterior medians of the log-space model discrepancy scale $\gamma$ and normalization width $\sigma_{\rm norm}$ were approximately $0.18$ and $0.17$, respectively. The weighted posterior samples and calibrated angular distributions for all data sets are available in the companion repository.

Figure~\ref{fig:global-cross-sections} shows five representative angular distributions, two used for calibration and three held out. We use 512 draws resampled from the weighted posterior to construct the predictive medians and the 68\% and 95\% predictive bands. 
The calibrated curves reproduce the main angular structure of the measurements, with some differences in the depths of the minima. For comparison, we also show the original Koning--Delaroche predictions computed with the full-order solver.

Figure~\ref{fig:coverage} summarizes pointwise coverage across all calibration and held-out distributions. The two coverage curves follow a similar trend. The predictive intervals are conservative at intermediate levels, with empirical coverage exceeding nominal coverage in both sets. At the 95\% level, both sets are close to nominal coverage. The coverage on the held-out distributions gives us confidence that the statistical model provides a reasonable estimate of pointwise predictive uncertainty for angular distributions outside the calibration set.
 
\section{Conclusions}\label{sec: conclusions}

We developed a Learned Reduced-Order Model (LROM) for neutron elastic scattering that evaluates differential cross sections orders of magnitude faster than conventional full-order solvers. The emulator represents the radial wavefunctions using reduced coordinates, which we choose as the amplitudes of a reduced basis constructed from full-order snapshots. The emulator then learns a system of implicit equations that characterizes how the reduced coordinates depend on the controlling parameters. We fit the coefficients by minimizing the sum of squared residuals evaluated at each training snapshot’s reduced coordinates and corresponding controlling parameters.

In the fixed-energy benchmark, LROM evaluated angular distributions faster and with smaller errors than the existing emulator software ROSE~\cite{odell2024rose} across the configurations tested. The resulting emulator enabled a global Bayesian calibration of a Koning--Delaroche-type neutron optical potential~\cite{koning2003local}.
The calibration required approximately $4.3\times10^6$ likelihood evaluations and took 13 hours on commodity hardware. Each likelihood evaluation used 180 angular distributions, and the run averaged about 90 likelihood evaluations per second including sampler overhead. The companion website~\cite{lrom_companion} provides the LROM package,
documentation, and posterior samples, and lets readers explore the calibrated angular distributions alongside measurements across isotopes and beam energies. Planned extensions of the LROM package include proton elastic scattering and additional observables such as the vector analyzing power $A_y$, which would expand the range of data available for optical-potential calibration.

We expect the LROM package to support ongoing efforts on Bayesian uncertainty quantification for nuclear reactions. Faster cross-section calculations would aid studies of how likelihood choices affect uncertainty estimates~\cite{pruitt2024role}, how angular coverage, measurements at nearby energies, and experimental
precision constrain the optical potential~\cite{catacora2019exploring}, and how new optical-potential forms can be developed and calibrated~\cite{beyer2026}. The LROM could also bring within reach on commodity hardware analyses that, until now, have relied on high-performance computing, such as global Bayesian calibrations of optical potentials~\cite{pruitt2023uncertainty}. Global optical potentials are largely calibrated to measurements on
stable nuclei, yet they are needed to predict reactions far from stability~\cite{hebborn2023optical}. An especially promising application of LROM would be to support Bayesian experimental design to identify which observables and kinematics would most reduce uncertainties in optical potential predictions for rare isotopes.

Nucleon--nucleus elastic scattering with an optical potential is relatively computationally inexpensive compared with several other nuclear reaction models. Coupled-channels calculations for deformed nuclei~\cite{catacora2026wavefunction},
explicit three- and four-body scattering calculations~\cite{mcglynn2026}, and time-dependent density functional calculations of heavy-ion reactions~\cite{godbey2022theoretical,ross2026sensitivity} are some examples that can be substantially more demanding. Adapting LROM to these problems centers on choosing reduced coordinates and fitting implicit equations from full-order solutions, an approach particularly attractive when
direct projection of the full-order operators is impractical. 

The continued development of full-order models is essential, since they provide the physics and solutions used to train and validate the emulators. Faster evaluations would let us study how uncertainties in these models describing nuclear structure and reaction dynamics propagate to observables in regimes where repeated full-order calculations are prohibitively expensive. Extending those studies would help theory tackle some of the questions at the frontier of nuclear science, including those addressed by experiments at rare-isotope facilities~\cite{hebborn2023optical} and through the search for new superheavy nuclei~\cite{godbey2025paths}.

\section*{Acknowledgments}

We thank useful conversations with Mike Silva, Chloë Hebborn and Patrick McGlynn, who have worked on extending the LROM approach to coupled channel scattering calculations. We are thankful for useful discussions with Diogenes Figueroa in the initial stages of the development of the LROM approach. We are thankful to Cole Pruitt for providing information regarding the KDUQ calibration.   

This work was supported by the Department of Energy
(DOE) under grant number DOE-DE-SC0026198 (STREAMLINE 2 Collaboration) and the National Science Foundation CSSI program under award No. OAC-2004601 (BAND Collaboration).  The work of F. M. N. was in part supported by the U.S. Department of Energy grant DE-SC0021422. 

\clearpage

\break
\bibliographystyle{apsrev4-1}

\bibliography{gevc.bib} 

@article{sanathanan1963transfer,
  title={Transfer function synthesis as a ratio of two complex polynomials},
  author={Sanathanan, C K and Koerner, J},
  journal={IEEE Trans. Autom. Control},
  volume={8}, number={1}, pages={56--58}, year={1963}
}

@article{taubin1991estimation,
  title={Estimation of planar curves, surfaces, and nonplanar space curves defined by implicit equations},
  author={Taubin, Gabriel},
  journal={IEEE Trans. Pattern Anal. Mach. Intell.},
  volume={13}, number={11}, pages={1115--1138}, year={1991}
}

@article{mangan2016inferring,
  title={Inferring biological networks by sparse identification of nonlinear dynamics},
  author={Mangan, Niall M and Brunton, Steven L and Proctor, Joshua L and Kutz, J Nathan},
  journal={IEEE Trans. Mol. Biol. Multi-Scale Commun.},
  volume={2}, number={1}, pages={52--63}, year={2016}
}

@article{kaheman2020sindy,
  title={SINDy-PI: a robust algorithm for parallel implicit sparse identification of nonlinear dynamics},
  author={Kaheman, Kadierdan and Kutz, J Nathan and Brunton, Steven L},
  journal={Proc. R. Soc. A},
  volume={476}, number={2242}, pages={20200279}, year={2020}
}

@article{furnstahl2020efficient,
title = {Efficient emulators for scattering using eigenvector continuation},
journal = {Phys. Lett. B},
volume = {809},
pages = {135719},
year = {2020},
issn = {0370-2693},
doi = {https://doi.org/10.1016/j.physletb.2020.135719},
url = {https://www.sciencedirect.com/science/article/pii/S0370269320305220},
author = {Furnstahl, R .J.  and Garcia, A. J.  and Millican, P. J.  and Zhang, Xilin },
}

@article{drischler2021toward,
title = {Toward emulating nuclear reactions using eigenvector continuation},
journal = {Phys. Lett. B},
volume = {823},
pages = {136777},
year = {2021},
issn = {0370-2693},
doi = {https://doi.org/10.1016/j.physletb.2021.136777},
url = {https://www.sciencedirect.com/science/article/pii/S0370269321007176},
author = {C. Drischler and M. Quinonez and P.G. Giuliani and A.E. Lovell and F.M. Nunes},
}

@book{quarteroni2015reduced,
  title="{Reduced Basis Methods for Partial Differential Equations: An Introduction}",
  author={Quarteroni, Alfio and Manzoni, Andrea and Negri, Federico},
  volume={92},
  year={2015},
  publisher={Springer},
  location={New York},
  doi={https://doi.org/10.1007/978-3-319-15431-2}
}

@book{thompson2009nuclear,
  title="{Nuclear Reactions for Astrophysics: Principles, Calculation and Applications of Low-Energy Reactions}",
  author={Thompson, Ian J and Nunes, Filomena M},
  year={2009},
  publisher={Cambridge University Press},
  location={Cambridge, England},
  doi={https://doi.org/10.1017/CBO9781139152150}
}

@article{barrault2004empirical,
  title={An `empirical interpolation’ method: application to efficient reduced-basis discretization of partial differential equations},
  author={Barrault, Maxime and Maday, Yvon and Nguyen, Ngoc Cuong and Patera, Anthony T},
  journal={C. R. Math.},
  volume={339},
  number={9},
  pages={667--672},
  year={2004},
  publisher={Elsevier},
  doi={https://doi.org/10.1016/j.crma.2004.08.006}
}

@article{melendez2022model,
    author = "Melendez, J. A. and Drischler, C. and Furnstahl, R. J. and Garcia, A. J. and Zhang, Xilin",
    title = "{Model reduction methods for nuclear emulators}",
    eprint = "2203.05528",
    archivePrefix = "arXiv",
    primaryClass = "nucl-th",
    doi = "10.1088/1361-6471/ac83dd",
    journal = "J. Phys. G",
    volume = "49",
    number = "10",
    pages = "102001",
    year = "2022"
}

@article{bonilla2022training,
  title={Training and projecting: A reduced basis method emulator for many-body physics},
  author={Bonilla, Edgard and Giuliani, Pablo and Godbey, Kyle and Lee, Dean},
  journal={Phys. Rev. C},
  volume={106},
  number={5},
  pages={054322},
  year={2022},
  publisher={APS},
doi={https://doi.org/10.1103/PhysRevC.106.054322}
}

@article{kay2022,
  title = {Quenching of Single-Particle Strength in $A=15$ Nuclei},
  author = {Kay, B. P. and Tang, T. L. and Tolstukhin, I. A. and Roderick, G. B. and Mitchell, A. J. and Ayyad, Y. and Bennett, S. A. and Chen, J. and Chipps, K. A. and Crawford, H. L. and Freeman, S. J. and Garrett, K. and Gott, M. D. and Hall, M. R. and Hoffman, C. R. and Jayatissa, H. and Macchiavelli, A. O. and MacGregor, P. T. and Sharp, D. K. and Wilson, G. L.},
  journal = {Phys. Rev. Lett.},
  volume = {129},
  issue = {15},
  pages = {152501},
  numpages = {6},
  year = {2022},
  month = {Oct},
  publisher = {American Physical Society},
  doi = {10.1103/PhysRevLett.129.152501},
  url = {https://link.aps.org/doi/10.1103/PhysRevLett.129.152501}
}

@article{wang2021,
  title = {Elastic scattering and breakup reactions of the proton drip-line nucleus $^{8}\mathrm{B}$ on $^{208}\mathrm{Pb}$ at 238 MeV},
  author = {Wang, K. and Yang, Y. Y. and Moro, A. M. and Guimar\~aes, V. and Lei, Jin and Pang, D. Y. and Duan, F. F. and Lou, J. L. and Zamora, J. C. and Wang, J. S. and Sun, Z. Y. and Ong, H. J. and Liu, X. and Xu, S. W. and Ma, J. B. and Ma, P. and Bai, Z. and Hu, Q. and Xu, X. X. and Gao, Z. H. and Yang, G. and Jin, S. Y. and Zhang, Y. H. and Zhou, X. H. and Hu, Z. G. and Xu, H. S.},
  collaboration = {RIBLL Collaboration},
  journal = {Phys. Rev. C},
  volume = {103},
  issue = {2},
  pages = {024606},
  numpages = {7},
  year = {2021},
  month = {Feb},
  publisher = {American Physical Society},
  doi = {10.1103/PhysRevC.103.024606},
  url = {https://link.aps.org/doi/10.1103/PhysRevC.103.024606}
}

@article{lovell2018,
	author = {Lovell, A. E. and Nunes, F. M.},
	title = {Constraining transfer cross sections using Bayes' theorem},
	journal = {Phys. Rev. C},
	volume = {97},
	pages = {16},
	year = {2018},
	url = {https://doi.org/10.1103/PhysRevC.97.064612},
}

@article{catacora2019,
	author = {Catacora-Rios, M. and King, G. B. and Lovell, A. E. and Nunes, F. M.},
	title = {Exploring experimental conditions to reduce uncertainties in the optical potential},
	journal = {Phys. Rev. C},
	volume = {100},
	pages = {10},
	year = {2019},
	url = {https://doi.org/10.1103/PhysRevC.100.064615},
}

@article{Lovell_2020,
	author = {A. E. Lovell and F. M. Nunes and M. Catacora-Rios and G. B. King},
	title = {Recent advances in the quantification of uncertainties in reaction theory},
	journal = {J. Phys. G: Nucl. Part. Phys},
	volume = {48},
	pages = {014001},
	year = {2020},
	url = {https://dx.doi.org/10.1088/1361-6471/abba72},
}

@article{catacora2021,
	author = {Catacora-Rios, M. and King, G. B. and Lovell, A. E. and Nunes, F. M.},
	title = {Statistical tools for a better optical model},
	journal = {Phys. Rev. C},
	volume = {104},
	pages = {9},
	year = {2021},
	url = {https://doi.org/10.1103/PhysRevC.104.064611},
}

@article{surer2022,
	author = {S\"urer, \"O. and Nunes, F. M. and Plumlee, M. and Wild, S. M.},
	title = {Uncertainty quantification in breakup reactions},
	journal = {Phys. Rev. C},
	volume = {106},
	pages = {12},
	year = {2022},
	url = {https://dx.doi.org/10.1103/PhysRevC.106.024607}
}

@article{kennedy2001bayesian,
  title={Bayesian calibration of computer models},
  author={Kennedy, Marc C and O'Hagan, Anthony},
  journal={Journal of the Royal Statistical Society: Series B (Statistical Methodology)},
  volume={63},
  number={3},
  pages={425--464},
  year={2001},
  publisher={Oxford University Press (OUP)},
  doi={http://dx.doi.org/10.1111/1467-9868.00294}
}

@incollection{Goreinov_2010,
	doi = {10.1142/9789812836021_0015},
	url = {https://doi.org/10.1142%2F9789812836021_0015},
	year = 2010,
	month = {apr},
	publisher = {{W}orld {S}cientific},
	pages = {247--256},
	author = {S. A. Goreinov and I. V. Oseledets and D. V. Savostyanov and E. E. Tyrtyshnikov and N. L. Zamarashkin},
	title = {How to Find a Good Submatrix},
	booktitle = {Matrix Methods: Theory, Algorithms and Applications}
}

@article{10.1093/mnras/84.8.592,
    author = {Noumerov, B. V.},
    title = "{A Method of Extrapolation of Perturbations}",
    journal = {Monthly Notices of the Royal Astronomical Society},
    volume = {84},
    number = {8},
    pages = {592-602},
    year = {1924},
    month = {06},
    issn = {0035-8711},
    doi = {10.1093/mnras/84.8.592},
    url = {https://doi.org/10.1093/mnras/84.8.592},
    eprint = {https://academic.oup.com/mnras/article-pdf/84/8/592/3661174/mnras84-0592.pdf},
}

@book{kutta1901beitrag,
  title={Beitrag zur n{\"a}herungsweisen Integration totaler Differentialgleichungen},
  author={Kutta, Wilhelm},
  year={1901},
  publisher={Teubner}
}

@article{runge1895numerische,
  title={{\"U}ber die numerische Aufl{\"o}sung von Differentialgleichungen},
  author={Runge, Carl},
  journal={Mathematische Annalen},
  volume={46},
  number={2},
  pages={167--178},
  year={1895},
  publisher={Springer},
 doi={http://dx.doi.org/10.1007/bf01446807}
}

@article{lane1958r,
  title={R-matrix theory of nuclear reactions},
  author={Lane, AM and Thomas, RG},
  journal={Reviews of Modern Physics},
  volume={30},
  number={2},
  pages={257},
  year={1958},
  publisher={APS},
  doi={https://doi.org/10.1103/RevModPhys.30.257}
}

@article{descouvemont2010r,
  title={The R-matrix theory},
  author={Descouvemont, Pierre and Baye, D},
  journal={Reports on progress in physics},
  volume={73},
  number={3},
  pages={036301},
  year={2010},
  publisher={IOP Publishing},
  doi={https://dx.doi.org/10.1088/0034-4885/73/3/036301}
}

@book{brunton2022data,
  title={Data-driven science and engineering: Machine learning, dynamical systems, and control},
  author={Brunton, Steven L and Kutz, J Nathan},
  year={2022},
  publisher={Cambridge University Press}
}

@article{hebborn2023optical,
  title={Optical potentials for the rare-isotope beam era},
  author={Hebborn, C and Nunes, FM and Potel, G and Dickhoff, WH and Holt, JW and Atkinson, MC and Baker, RB and Barbieri, C and Blanchon, G and Burrows, M and others},
  journal={Journal of Physics G: Nuclear and Particle Physics},
  volume={50},
  number={6},
  pages={060501},
  year={2023},
  publisher={IOP Publishing},
  doi = {https://dx.doi.org/10.1088/1361-6471/acc348}
}

@article{koning2003local,
  title={Local and global nucleon optical models from 1 keV to 200 MeV},
  author={Koning, AJ and Delaroche, JP},
  journal={Nuclear Physics A},
  volume={713},
  number={3-4},
  pages={231--310},
  year={2003},
  publisher={Elsevier},
  doi={https://doi.org/10.1016/S0375-9474(02)01321-0}
}

@article{PEREY1962353,
title = {A non-local potential model for the scattering of neutrons by nuclei},
journal = {Nuclear Physics},
volume = {32},
pages = {353-380},
year = {1962},
issn = {0029-5582},
doi = {https://doi.org/10.1016/0029-5582(62)90345-0},
url = {https://www.sciencedirect.com/science/article/pii/0029558262903450},
author = {F. Perey and B. Buck}
}

@article{feshbach1958,
title = {Unified theory of nuclear reactions},
journal = {Annals of Physics},
volume = {5},
number = {4},
pages = {357-390},
year = {1958},
issn = {0003-4916},
doi = {https://doi.org/10.1016/0003-4916(58)90007-1},
url = {https://www.sciencedirect.com/science/article/pii/0003491658900071},
author = {Herman Feshbach}
}

@article{pruitt2023uncertainty,
  title={Uncertainty-quantified phenomenological optical potentials for single-nucleon scattering},
  author={Pruitt, CD and Escher, JE and Rahman, R},
  journal={Physical Review C},
  volume={107},
  number={1},
  pages={014602},
  year={2023},
  publisher={APS},
doi={https://doi.org/10.1103/PhysRevC.107.014602}
}

@article{odell2024rose,
  title={ROSE: A reduced-order scattering emulator for optical models},
  author={Odell, Daniel and Giuliani, Pablo and Beyer, Kyle and Catacora-Rios, Manuel and Chan, MY-H and Bonilla, Edgard and Furnstahl, Richard J and Godbey, Kyle and Nunes, Filomena M},
  journal={Physical Review C},
  volume={109},
  number={4},
  pages={044612},
  year={2024},
  publisher={APS}
}

@article{catacora2026wavefunction,
  title={Wavefunction-based emulation of coupled-channels scattering with nonaffinely parametrized interactions},
  author={Catacora-Rios, M and Beyer, Kyle and Giuliani, Pablo and Godbey, Kyle and Furnstahl, Richard J and Nunes, FM},
  journal={Physical Review C},
  volume={113},
  number={4},
  pages={044623},
  year={2026},
  publisher={APS}
}

@article{champion2019data,
  title={Data-driven discovery of coordinates and governing equations},
  author={Champion, Kathleen and Lusch, Bethany and Kutz, J Nathan and Brunton, Steven L},
  journal={Proceedings of the National Academy of Sciences},
  volume={116},
  number={45},
  pages={22445--22451},
  year={2019},
  publisher={National Academy of Sciences}
}

@misc{catacorarios2026,
      title={Emulation of coupled-channels scattering for strongly deformed nuclei}, 
      author={M. Catacora-Rios and Kyle Beyer and Jin Lei and Filomena Nunes},
      year={2026},
      eprint={2610.03910},
      archivePrefix={arXiv},
      primaryClass={nucl-th},
      url={https://arxiv.org/abs/2610.03910}, 
}

@article{paxman2026,
  title = {Direct transfer to $^{46,48}\mathrm{K}$ as a survey of the $\ensuremath{\pi}({s}_{1/2})\text{\ensuremath{-}}\ensuremath{\nu}(sdpf)$ interaction},
  author = {Paxman, C. J. and Matta, A. and Catford, W. N. and Brown, B. A. and Lotay, G. and Assi{\'e}, M. and Cl{\'e}ment, E. and Lemasson, A. and Ramos, D. and Orr, N. A. and Galtarossa, F. and Girard-Alcindor, V. and Dudouet, J. and Achouri, N. L. and Ackermann, D. and Barrientos, D. and Beaumel, D. and Bednarczyk, P. and Benzoni, G. and Bracco, A. and Canete, L. and Cederwall, B. and Ciemala, M. and Delahaye, P. and Doherty, D. T. and Domingo-Pardo, C. and Fern{\'a}ndez-Dom{\'{\i}}nguez, B. and Fern{\'a}ndez, D. and Flavigny, F. and Foug{\`e}res, C. and de France, G. and Franchoo, S. and Gadea, A. and Gibelin, J. and Gonz{\'a}lez, V. and Gottardo, A. and Goyal, N. and Hammache, F. and Harkness-Brennan, L. J. and Harrouz, D. S. and Jacquot, B. and Judson, D. S. and Jungclaus, A. and Ka{\ifmmode \mbox{\c{s}}\else \c{s}\fi{}}ka{\ifmmode \mbox{\c{s}}\else \c{s}\fi{}}, A. and Korten, W. and Labiche, M. and Lalanne, L. and Lenain, C. and Leoni, S. and Ljungvall, J. and Lois-Fuentes, J. and Lokotko, T. and Lopez-Martens, A. and Maj, A. and Marqu{\'e}s, F. M. and Martel, I. and Menegazzo, R. and Mengoni, D. and Million, B. and Nyberg, J. and P{\'e}rez-Vidal, R. M. and Plagnol, L. and Podoly{\'a}k, Zs. and Pullia, A. and Quintana, B. and Regueira-Castro, D. and Reiter, P. and Rejmund, M. and Rezynkina, K. and Sanchis, E. and {\ifmmode \mbox{\c{S}}\else \c{S}\fi{}}enyi{\ifmmode \breve{g}\else \u{g}\fi{}}it, M. and de S{\'e}r{\'e}ville, N. and Siciliano, M. and Sohler, D. and Stezowski, O. and Thomas, J.-C. and Utepov, A. and Valiente-Dob{\'o}n, J. J. and Verney, D. and Zieli{\ifmmode \acute{n}\else \'{n}\fi{}}ska, M.},
  journal = {Phys. Rev. C},
  volume = {114},
  issue = {4},
  pages = {044318},
  numpages = {18},
  year = {2026},
  month = {Oct},
  publisher = {American Physical Society},
  doi = {10.1103/z145-rfy7},
  url = {https://link.aps.org/doi/10.1103/z145-rfy7}
}

@article{salinas2026,
  title = {Persistence of collectivity in the low-lying states of $^{30,31}\mathrm{Na}$ inside the $N=20$ island of inversion},
  author = {Salinas, R. and Iwasaki, H. and Revel, A. and Brown, B. A. and Ash, J. and Bazin, D. and Chen, J. and Elder, R. and Farris, P. and Gade, A. and Grinder, M. and Kobayashi, N. and Li, J. and Longfellow, B. and Mijatovi{\ifmmode \acute{c}\else \'{c}\fi{}}, T. and Pereira, J. and Sanchez, A. and Spieker, M. and Utsuno, Y. and Weisshaar, D. and Wu, J.},
  journal = {Phys. Rev. C},
  volume = {113},
  issue = {1},
  pages = {014330},
  numpages = {9},
  year = {2026},
  month = {Jan},
  publisher = {American Physical Society},
  doi = {10.1103/zp75-1ctq},
  url = {https://link.aps.org/doi/10.1103/zp75-1ctq}
}

@misc{sullivan2026,
      title={Bayesian calibration of a regional optical potential and uncertainty-quantified predictions for compound nucleus reactions}, 
      author={Samuel Sullivan and Kyle Beyer and Filomena Nunes and Paul Stevenson and James Benstead and Lee Morgan},
      year={2026},
      eprint={2609.20120},
      archivePrefix={arXiv},
      primaryClass={nucl-th},
      url={https://arxiv.org/abs/2609.20120}, 
}

@misc{beyer2026,
      title={The East Lansing Model: a Bayesian uncertainty quantified optical potential for rare isotopes}, 
      author={K. Beyer and F. M. Nunes},
      year={2026},
      eprint={2603.28599},
      archivePrefix={arXiv},
      primaryClass={nucl-th},
      url={https://arxiv.org/abs/2603.28599}, 
}

@article{burrows2017,
    author ="Burrows, M. and Elster, Ch. and Popa, G. and Launey, K. D. and Nogga, A. and Maris, P.",
    title ="{Ab initio Translationally Invariant Nonlocal One-body Densities from No-core Shell-model Theory}",
    eprint ="1711.07080",
    archivePrefix ="arXiv",
    primaryClass ="nucl-th",
    doi ="10.1103/PhysRevC.97.024325",
    journal ="Phys. Rev. C",
    volume ="97",
    number ="2",
    pages ="024325",
    year ="2018"
}

@article{rotureau2018,
  title ={Microscopic optical potentials for calcium isotopes},
  oauthor ={Rotureau, J. and Danielewicz, P. and Hagen, G. and Jansen, G. R. and Nunes, F. M.},
  author ={Rotureau, J. and others},
  journal ={Phys. Rev. C},
  volume ={98},
  pages ={044625},
  numpages ={10},
  year ={2018},
  month ={Oct},
  publisher ={American Physical Society},
  doi ={10.1103/PhysRevC.98.044625},
  url ={https://link.aps.org/doi/10.1103/PhysRevC.98.044625}
}

@article{idini2019,
  title ={Ab Initio Optical Potentials and Nucleon Scattering on Medium Mass Nuclei},
  oauthor ={Idini, A. and Barbieri, C. and Navr\'atil, P.},
  author ={Idini, A. and others},
  journal ={Phys. Rev. Lett.},
  volume ={123},
  pages ={092501},
  numpages ={6},
  year ={2019},
  month ={Aug},
  publisher ={American Physical Society},
  doi ={10.1103/PhysRevLett.123.092501},
  url ={https://link.aps.org/doi/10.1103/PhysRevLett.123.092501}
}

@article{burrows2020,
    aauthor ="Burrows, M. and Baker, R. B. and Elster, Ch. and Weppner, S. P. and Launey, K. D. and Maris, P. and Popa, G.",
    author ="Burrows, M. and others",
    title ="{Ab initio Leading Order Effective Potentials for Elastic Nucleon-Nucleus Scattering}",
    doi ="10.1103/PhysRevC.102.034606",
  url="https://doi.org/10.1103/PhysRevC.102.034606",
    journal ="Phys. Rev. C",
    volume ="102",
    number ="3",
    pages ="034606",
    year ="2020"
}

@article{whitehead2021,
  title ={Global Microscopic Description of Nucleon-Nucleus Scattering with Quantified Uncertainties},
  author ={Whitehead, T. R. and Lim, Y. and Holt, J. W.},
  journal ={Phys. Rev. Lett.},
  volume ={127},
  pages ={182502},
  numpages ={6},
  year ={2021},
  month ={Oct},
  publisher ={American Physical Society},
  doi ={10.1103/PhysRevLett.127.182502},
  url ={https://link.aps.org/doi/10.1103/PhysRevLett.127.182502}
}

@article{ch89,
	author ={R.L. Varner and W.J. Thompson and T.L. McAbee and E.J. Ludwig and T.B. Clegg},
	doi ={http://dx.doi.org/10.1016/0370-1573(91)90039-O},
	journal ={Phys. Rep.},
	number ={2},
	pages ={57},
	title ={A global nucleon optical model potential},
	url ={http://www.sciencedirect.com/science/article/pii/037015739190039O},
	volume ={201},
	year ={1991}}

@article{dickhoff2019,
   title={Recent developments for the optical model of nuclei},
   volume={105},
   ISSN={0146-6410},
   url={http://dx.doi.org/10.1016/j.ppnp.2018.11.002},
   DOI={10.1016/j.ppnp.2018.11.002},
   journal={Progress in Particle and Nuclear Physics},
   publisher={Elsevier BV},
   author={Dickhoff, W.H. and Charity, R.J.},
   year={2019},
   month=Mar, pages={252–299} }

@software{Beyer_JITR,
author = {Beyer, Kyle},
license = {BSD-3-Clause},
month = oct,
title = {{JITR}},
url = {https://github.com/beykyle/jitr},
version = {3.0.1},
year = {2026}
}

@article{koning2023talys,
  title={TALYS: modeling of nuclear reactions},
  author={Koning, Arjan and Hilaire, Stephane and Goriely, Stephane},
  journal={The European Physical Journal A},
  volume={59},
  number={6},
  pages={131},
  year={2023},
  publisher={Springer}
}

@misc{pruittPersonalCommunication, 
author = {Pruitt, Cole D.}, 
note = {Personal communication}
}

@article{beyer2026east,
  title={The East Lansing Model: a Bayesian uncertainty quantified optical potential for rare isotopes},
  author={Beyer, K and Nunes, FM},
  journal={arXiv preprint arXiv:2603.28599},
  year={2026}
}

@article{data2022exfor,
  title={Exfor},
  author={Data, Experimental Nuclear Reaction},
  journal={CSISRS https://www-nds. iaea. org/exfor},
  year={2022}
}

@article{odell2022performing,
  title={Performing bayesian analyses with AZURE2 using BRICK: An application to the 7Be system},
  author={Odell, Daniel and Brune, Carl R and Phillips, Daniel R and deBoer, Richard James and Paneru, Som Nath},
  journal={Frontiers in Physics},
  volume={10},
  pages={888476},
  year={2022},
  publisher={Frontiers Media SA}
}

@article{Karamanis2022, doi = {10.21105/joss.04634}, url = {https://doi.org/10.21105/joss.04634}, year = {2022}, publisher = {The Open Journal}, volume = {7}, number = {79}, pages = {4634}, author = {Karamanis, Minas and Nabergoj, David and Beutler, Florian and Peacock, John A. and Seljak, Uro{\v{s}}}, title = {pocoMC: A Python package for accelerated Bayesian inference in astronomy and cosmology}, journal = {Journal of Open Source Software} }

@article{pruitt2024role,
  title={Role of the likelihood for elastic scattering uncertainty quantification},
  author={Pruitt, Cole Davis and Lovell, Amy Elizabeth and Hebborn, Chloe and Nunes, FM},
  journal={Physical Review C},
  volume={110},
  number={6},
  pages={064606},
  year={2024},
  publisher={APS}
}

@article{catacora2019exploring,
  title={Exploring experimental conditions to reduce uncertainties in the optical potential},
  author={Catacora-Rios, Manuel and King, Garrett B and Lovell, Amy Elizabeth and Nunes, FM},
  journal={Physical Review C},
  volume={100},
  number={6},
  pages={064615},
  year={2019},
  publisher={APS}
}

@article{godbey2022theoretical,
  title={Theoretical uncertainty quantification for heavy-ion fusion},
  author={Godbey, Kyle and Umar, AS and Simenel, Cedric},
  journal={Physical Review C},
  volume={106},
  number={5},
  pages={L051602},
  year={2022},
  publisher={APS}
}

@article{ross2026sensitivity,
  title={Sensitivity of quasifission dynamics to the nuclear symmetry energy in $\^{}$\{$48$\}$ $ Ca+ $\^{}$\{$249$\}$ $ Cf},
  author={Ross, C and Gumbel, R and Godbey, K and Umar, AS},
  journal={arXiv preprint arXiv:2609.29830},
  year={2026}
}

@article{godbey2025paths,
  title={Paths to superheavy nuclei},
  author={Godbey, Kyle and Nunes, FM and Albertsson, Martin and Cook, KJ and Gates, JM and Hagel, K and Hagino, K and Kowal, M and Lei, Jin and Lubian, J and others},
  journal={Journal of Physics G: Nuclear and Particle Physics},
  volume={52},
  number={12},
  pages={120501},
  year={2025},
  publisher={IOP Publishing}
}

@article{boehnlein2022colloquium,
  title={Colloquium: Machine learning in nuclear physics},
  author={Boehnlein, Amber and Diefenthaler, Markus and Sato, Nobuo and Schram, Malachi and Ziegler, Veronique and Fanelli, Cristiano and Hjorth-Jensen, Morten and Horn, Tanja and Kuchera, Michelle P and Lee, Dean and others},
  journal={Reviews of modern physics},
  volume={94},
  number={3},
  pages={031003},
  year={2022},
  publisher={APS}
}

@article{cook2025parametric,
  title={Parametric matrix models},
  author={Cook, Patrick and Jammooa, Danny and Hjorth-Jensen, Morten and Lee, Daniel D and Lee, Dean},
  journal={Nature Communications},
  volume={16},
  number={1},
  pages={5929},
  year={2025},
  publisher={Nature Publishing Group UK, London}
}

@article{peherstorfer2016data,
  title={Data-driven operator inference for nonintrusive projection-based model reduction},
  author={Peherstorfer, Benjamin and Willcox, Karen},
  journal={Computer Methods in Applied Mechanics and Engineering},
  volume={306},
  pages={196--215},
  year={2016},
  publisher={Elsevier}
}

@article{mlinaric2023optimal,
  title={-optimal reduced-order modeling using parameter-separable forms},
  author={Mlinari{\'c}, Petar and Gugercin, Serkan},
  journal={SIAM journal on scientific computing},
  volume={45},
  number={2},
  pages={A554--A578},
  year={2023},
  publisher={SIAM}
}

@article{couplet2005calibrated,
  title={Calibrated reduced-order POD-Galerkin system for fluid flow modelling},
  author={Couplet, M and Basdevant, C and Sagaut, P},
  journal={Journal of Computational Physics},
  volume={207},
  number={1},
  pages={192--220},
  year={2005},
  publisher={Elsevier}
}

@article{sharma2021data,
  title={Data-driven identification of nonlinear power system dynamics using output-only measurements},
  author={Sharma, Pranav and Ajjarapu, Venkataramana and Vaidya, Umesh},
  journal={IEEE Transactions on Power Systems},
  volume={37},
  number={5},
  pages={3458--3468},
  year={2021},
  publisher={IEEE}
}

@article{bradde2022data,
  title={Data-driven extraction of uniformly stable and passive parameterized macromodels},
  author={Bradde, Tommaso and Grivet-Talocia, Stefano and Zanco, Alessandro and Calafiore, Giuseppe C},
  journal={IEEE Access},
  volume={10},
  pages={15786--15804},
  year={2022},
  publisher={IEEE}
}

@article{jin2025surrogate,
  title={Surrogate models for linear response},
  author={Jin, L and Ravli{\'c}, Ante and Giuliani, P and Godbey, K and Nazarewicz, W},
  journal={Physical review research},
  volume={7},
  number={4},
  pages={043347},
  year={2025},
  publisher={APS}
}

@article{mcquarrie2023nonintrusive,
  title={Nonintrusive reduced-order models for parametric partial differential equations via data-driven operator inference},
  author={McQuarrie, Shane A and Khodabakhshi, Parisa and Willcox, Karen E},
  journal={SIAM Journal on Scientific Computing},
  volume={45},
  number={4},
  pages={A1917--A1946},
  year={2023},
  publisher={SIAM}
}

@article{drischler2023buqeye,
  title={BUQEYE guide to projection-based emulators in nuclear physics},
  author={Drischler, C and Melendez, JA and Furnstahl, RJ and Garcia, AJ and Zhang, Xilin},
  journal={Frontiers in Physics},
  volume={10},
  pages={1092931},
  year={2023},
  publisher={Frontiers Media SA}
}

@misc{lrom_companion,
  title        = {{LROM} Scattering: Paper Companion},
  howpublished = {\url{https://lrom.ascsn.net/}},
  note         = {Interactive companion website}
}

@misc{mcglynn2026,
      title={Development of an accurate formalism to predict properties of two-neutron halo nuclei: case study of $^{22}$C}, 
      author={Patrick McGlynn and Chloë Hebborn},
      year={2026},
      eprint={2602.15765},
      archivePrefix={arXiv},
      primaryClass={nucl-th},
      url={https://arxiv.org/abs/2602.15765}, 
}
\end{document}